\documentclass[conference]{IEEEtran}
\usepackage[T1]{fontenc}
\usepackage[utf8]{inputenc}
\usepackage{amsmath,amssymb}

\usepackage{amsthm}
\usepackage{cite,booktabs,array,graphicx,xcolor,microtype,url}
\usepackage{tikz}
\usepackage{flushend}
\usetikzlibrary{arrows.meta,positioning,calc,decorations.pathreplacing,fit,backgrounds}
\usepackage{hyperref}
\definecolor{cblue}{HTML}{0072B2}
\definecolor{cverm}{HTML}{C44E00}
\definecolor{cgreen}{HTML}{00795A}
\definecolor{cgold}{HTML}{E69F00}
\definecolor{csky}{HTML}{56B4E9}
\definecolor{cgrey}{HTML}{6B6B6B}
\definecolor{clight}{HTML}{E9EDF1}
\hypersetup{colorlinks,allcolors=cblue}
\theoremstyle{plain}
\newtheorem{theorem}{Theorem}
\newtheorem{lemma}{Lemma}
\newtheorem{proposition}{Proposition}
\newtheorem{corollary}{Corollary}
\newcommand{\arx}[1]{\href{https://arxiv.org/abs/#1}{arXiv:#1}}
\tikzset{every picture/.style={font=\footnotesize},
  >={Stealth[length=1.6mm]},
  box/.style={draw=cgrey,rounded corners=1.5pt,align=center,inner sep=3pt,fill=white},
  dot/.style={circle,fill=black,inner sep=0pt,minimum size=4pt}}

\newcommand{\sgn}{\operatorname{sgn}}
\newcommand{\NP}{\mathrm{NP}}
\newcommand{\PP}{\mathrm{P}}
\hypersetup{pdftitle={Maximum Linear Arrangement Is NP-Complete on Trees of Diameter Six},pdfauthor={S M Abdulla Al Mamun, Mohd. Ruhul Ameen, Toma Sarkar, Akif Islam}}
\title{Maximum Linear Arrangement Is NP-Complete\\ on Trees of Diameter Six}
\author{\IEEEauthorblockN{S M Abdulla Al Mamun\textsuperscript{1}, Mohd. Ruhul Ameen\textsuperscript{1}, Toma Sarkar\textsuperscript{2}, Akif Islam\textsuperscript{3}}
\IEEEauthorblockA{\textsuperscript{1}Department of Computer Science, The University of Manchester, UK\\
\textsuperscript{2}Department of Computer Science and Engineering, Varendra University, Bangladesh\\
\textsuperscript{3}Department of Computer Science and Engineering, University of Rajshahi, Bangladesh\\
\{abdulla5akash, nilusarkar82, iamakifislam\}@gmail.com, mohdruhul.ameen@postgrad.manchester.ac.uk}}

\begin{document}
\maketitle
\suppressfloats[t]
\begin{abstract}
Place the vertices of a tree on a line, one per position, so that the total length of the edges is as large as possible. How hard is this problem? For trees the question was open. We prove that the decision version is NP-complete, even for trees without weights whose diameter is six. The reduction starts from a balancing problem: give each element of a set system a sign so that every set has sum zero. Each element becomes a branch of the tree, and vertex degrees record which sets contain it. Long arrangements must direct each branch almost entirely one way, and these directions give back the signs. The reduction also shows that the optimum is hard to approximate within any fixed multiple of the number of vertices. In contrast, a polynomial-time approximation scheme exists for trees. Lean checks the equivalence at the heart of the reduction.
\end{abstract}

\section{Introduction}
\begin{figure}[t]
\centering
\begin{tikzpicture}
\draw[cblue,line width=.9pt] (0, 0.75)--(0.75, 0.35);
\draw[cblue,line width=.9pt] (0.75, 0.35)--(0, -0.05);
\draw[cblue,line width=.9pt] (0.75, 0.35)--(1.6, 0.35);
\draw[cblue,line width=.9pt] (1.6, 0.35)--(2.35, 0.75);
\draw[cblue,line width=.9pt] (1.6, 0.35)--(2.35, -0.05);
\node[circle,draw=cgrey,fill=white,inner sep=0,minimum size=.38cm,font=\scriptsize] at (0,0.75) {a};
\node[circle,draw=cgrey,fill=white,inner sep=0,minimum size=.38cm,font=\scriptsize] at (0.75,0.35) {b};
\node[circle,draw=cgrey,fill=white,inner sep=0,minimum size=.38cm,font=\scriptsize] at (0,-0.05) {c};
\node[circle,draw=cgrey,fill=white,inner sep=0,minimum size=.38cm,font=\scriptsize] at (1.6,0.35) {d};
\node[circle,draw=cgrey,fill=white,inner sep=0,minimum size=.38cm,font=\scriptsize] at (2.35,0.75) {e};
\node[circle,draw=cgrey,fill=white,inner sep=0,minimum size=.38cm,font=\scriptsize] at (2.35,-0.05) {f};
\node[font=\scriptsize] at (1.17,-.55) {tree $T$};
\draw[cblue,line width=.9pt] (3.600,0.95) .. controls +(0,0.370) and +(0,0.370) .. (4.460,0.95);
\node[font=\scriptsize,text=cblue,fill=white,inner sep=.6pt] at (4.030,1.228) {1};
\draw[cblue,line width=.9pt] (4.460,0.95) .. controls +(0,0.370) and +(0,0.370) .. (5.320,0.95);
\node[font=\scriptsize,text=cblue,fill=white,inner sep=.6pt] at (4.890,1.228) {1};
\draw[cblue,line width=.9pt] (4.460,0.95) .. controls +(0,0.540) and +(0,0.540) .. (6.180,0.95);
\node[font=\scriptsize,text=cblue,fill=white,inner sep=.6pt] at (5.320,1.355) {2};
\draw[cblue,line width=.9pt] (6.180,0.95) .. controls +(0,0.370) and +(0,0.370) .. (7.040,0.95);
\node[font=\scriptsize,text=cblue,fill=white,inner sep=.6pt] at (6.610,1.228) {1};
\draw[cblue,line width=.9pt] (6.180,0.95) .. controls +(0,0.540) and +(0,0.540) .. (7.900,0.95);
\node[font=\scriptsize,text=cblue,fill=white,inner sep=.6pt] at (7.040,1.355) {2};
\node[circle,draw=cgrey,fill=white,inner sep=0,minimum size=.38cm,font=\scriptsize] at (3.600,0.95) {a};
\node[circle,draw=cgrey,fill=white,inner sep=0,minimum size=.38cm,font=\scriptsize] at (4.460,0.95) {b};
\node[circle,draw=cgrey,fill=white,inner sep=0,minimum size=.38cm,font=\scriptsize] at (5.320,0.95) {c};
\node[circle,draw=cgrey,fill=white,inner sep=0,minimum size=.38cm,font=\scriptsize] at (6.180,0.95) {d};
\node[circle,draw=cgrey,fill=white,inner sep=0,minimum size=.38cm,font=\scriptsize] at (7.040,0.95) {e};
\node[circle,draw=cgrey,fill=white,inner sep=0,minimum size=.38cm,font=\scriptsize] at (7.900,0.95) {f};
\node[font=\scriptsize] at (5.75,.55) {order $abcdef$: total length 7};
\draw[cblue,line width=.9pt] (4.460,-1.75) .. controls +(0,1.400) and +(0,1.400) .. (7.900,-1.75);
\node[font=\scriptsize,text=cblue,fill=white,inner sep=.6pt] at (6.180,-0.700) {4};
\draw[cblue,line width=.9pt] (5.320,-1.75) .. controls +(0,1.100) and +(0,1.100) .. (7.900,-1.75);
\node[font=\scriptsize,text=cblue,fill=white,inner sep=.6pt] at (6.610,-0.925) {3};
\draw[cblue,line width=.9pt] (3.600,-1.75) .. controls +(0,1.700) and +(0,1.700) .. (7.900,-1.75);
\node[font=\scriptsize,text=cblue,fill=white,inner sep=.6pt] at (5.750,-0.475) {5};
\draw[cblue,line width=.9pt] (3.600,-1.75) .. controls +(0,1.100) and +(0,1.100) .. (6.180,-1.75);
\node[font=\scriptsize,text=cblue,fill=white,inner sep=.6pt] at (4.890,-0.925) {3};
\draw[cblue,line width=.9pt] (3.600,-1.75) .. controls +(0,1.400) and +(0,1.400) .. (7.040,-1.75);
\node[font=\scriptsize,text=cblue,fill=white,inner sep=.6pt] at (5.320,-0.700) {4};
\node[circle,draw=cgrey,fill=white,inner sep=0,minimum size=.38cm,font=\scriptsize] at (4.460,-1.75) {a};
\node[circle,draw=cgrey,fill=white,inner sep=0,minimum size=.38cm,font=\scriptsize] at (7.900,-1.75) {b};
\node[circle,draw=cgrey,fill=white,inner sep=0,minimum size=.38cm,font=\scriptsize] at (5.320,-1.75) {c};
\node[circle,draw=cgrey,fill=white,inner sep=0,minimum size=.38cm,font=\scriptsize] at (3.600,-1.75) {d};
\node[circle,draw=cgrey,fill=white,inner sep=0,minimum size=.38cm,font=\scriptsize] at (6.180,-1.75) {e};
\node[circle,draw=cgrey,fill=white,inner sep=0,minimum size=.38cm,font=\scriptsize] at (7.040,-1.75) {f};
\node[font=\scriptsize] at (5.75,-2.15) {order $dacefb$: total length \textbf{19} (maximum)};\end{tikzpicture}
\caption{A tree and two of its arrangements. Numbers on the arcs are edge lengths. The maximum linear arrangement problem asks for the largest possible total.}
\label{fig:intro}
\end{figure}
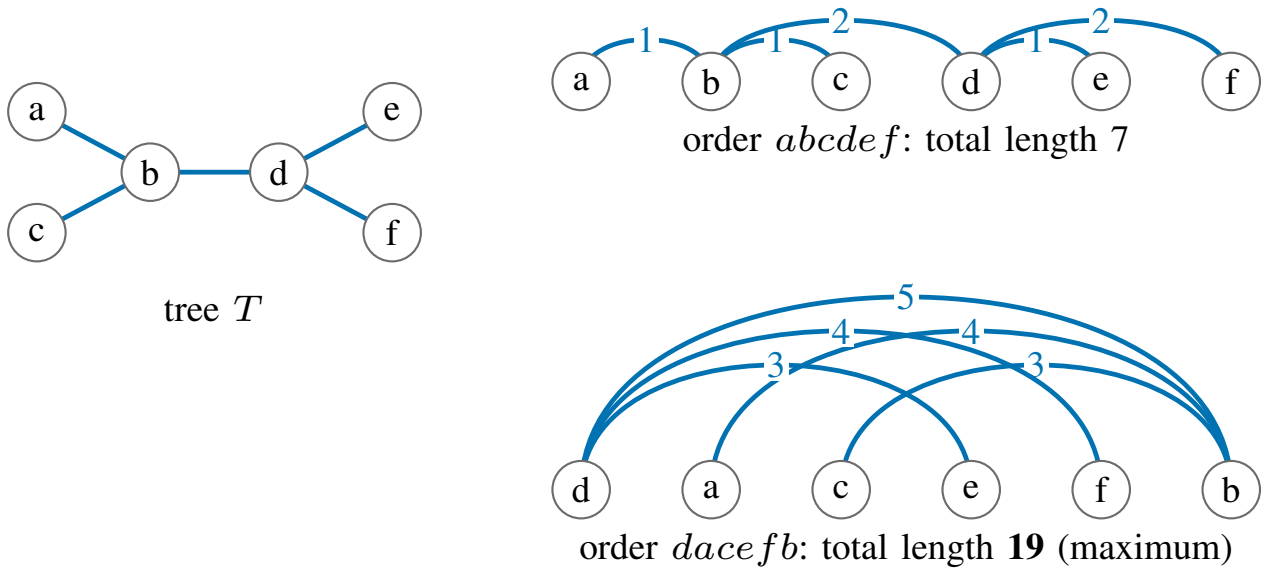

Consider the tree with six vertices in Fig.~\ref{fig:intro}. We place its vertices on six positions of a line. The length of an edge is the distance between its two ends. The order $abcdef$ gives total length 7. The order $dacefb$ gives 19, and no order does better. It puts the two centers $b$ and $d$ at the two ends, and each leaf near the center that it is \emph{not} joined to.

For six vertices one can try all orders. For large trees this is impossible, and one long edge can take positions that other edges need. Let $G=(V,E)$ be a simple graph with $N$ vertices. For a bijection $p:V\to\{0,\dots,N-1\}$ define
\[
D_G(p)=\sum_{\{u,v\}\in E}|p(u)-p(v)|,\qquad M(G)=\max_pD_G(p).
\]
The decision problem \emph{maximum linear arrangement} (MaxLA) asks whether $M(G)\ge K$ for a given integer $K$. All edges have weight one, and every order is allowed.

The opposite problem, making the total as small as possible, can be solved in polynomial time on trees \cite{chung}. For the maximum on trees, the complexity was open. Alemany-Puig, Esteban and Ferrer-i-Cancho \cite[Sec.~7]{main} ask for a polynomial algorithm, if one exists. Alemany-Puig \cite[Sec.~6.6]{thesis} also raises the possibility that the problem is NP-hard. We answer the question.

\begin{theorem}\label{main}
MaxLA is NP-complete on trees of diameter at most six. It stays NP-complete if the diameter must be exactly six.
\end{theorem}

So no polynomial algorithm finds the maximum on all trees unless $\PP=\NP$. This tells algorithm designers where to look instead: at special trees, at restricted orders, or at approximation. We also show how far approximation can go. An error of $cN$ is too much to ask for, for any constant $c$. But a relative error of $\varepsilon$ is possible in polynomial time for every fixed $\varepsilon>0$.

\section{Background}
Table~\ref{tab:land} shows what is known about MaxLA. For general graphs it is NP-hard, as noted in \cite[Sec.~6.6]{thesis}. Das and Needleman \cite[Thm.~6]{das} proved NP-completeness on bipartite graphs. Their graphs contain cycles of length four, since two vertices can share many neighbors. A tree cannot do this, so another construction is needed.

On the positive side, the work on trees follows two routes. The first restricts the tree. There are exact algorithms for paths, spiders and trees with two branching vertices \cite{main}. DeVos and Nurse \cite[Sec.~4]{devos} give an algorithm for bounded-degree trees, where the maximum degree appears in the exponent. A solver of Ga{\l}\k{a}zka and Wdowicka \cite{branch} is exponential only in the number of branching vertices. The second route restricts the orders. If edges may not cross, linear time is enough \cite{planar}. If one color class must come entirely before the other, the best order is within a factor $3/2$ of the maximum \cite{main}.

None of these covers all trees and all orders. The table in Nurse's thesis \cite[Table~A.1]{nurse} lists the case of trees as open.

\begin{table}[t]
\caption{Complexity of MaxLA. Trees were the open case.}
\label{tab:land}
\centering
\begin{tabular}{@{}lll@{}}
\toprule
Input & Result & Source\\
\midrule
bipartite graphs & NP-complete & \cite{das}\\
paths, spiders, two branchings & polynomial & \cite{main}\\
trees of bounded degree & polynomial & \cite{devos}\\
trees, no crossing edges & linear time & \cite{planar}\\
trees, factor $3/2$ & polynomial & \cite{main}\\
\midrule
\textbf{trees of diameter six} & \textbf{NP-complete} & Theorem~\ref{main}\\
\textbf{trees, error $cN$} & \textbf{NP-hard} & Prop.~\ref{gap}\\
\textbf{trees, factor $1-\varepsilon$} & \textbf{polynomial} & Prop.~\ref{ptas}\\
\bottomrule
\end{tabular}
\end{table}

\section{Overview of the Reduction}
We start from a balancing problem. The input is a $0/1$ matrix $A$ with $m$ rows and $n$ columns. Row $j$ describes the set $S_j=\{i:A_{ji}=1\}$. We look for signs $x\in\{-1,1\}^n$ with
\begin{equation}\label{rows}
b_j(x)=\sum_{i\in S_j}x_i=0\qquad\text{for every row }j.
\end{equation}
Charikar, Newman and Nikolov \cite[Thm.~1.1]{cnn} proved that it is NP-hard to tell systems with such signs from systems where some $|b_j(x)|$ must be of order $\sqrt n$. An exact test for \eqref{rows} would separate the two. So testing \eqref{rows} is NP-hard.

\begin{figure}[t]
\centering
\begin{tikzpicture}[x=1cm,y=1cm]
\node[box,text width=1.75cm] (a) at (0,0) {matrix $A$\\ signs $x_i$?};
\node[box,text width=1.75cm,fill=cblue!12,draw=cblue] (b) at (3.05,0) {tree $T$, threshold $K$};
\node[box,text width=1.75cm] (c) at (6.1,0) {arrangement of length $\ge K$?};
\draw[->] (a)--node[above,font=\scriptsize]{Sec.~\ref{sec:tree}}(b);\draw[->] (b)--(c);
\draw[->,cgreen,line width=.9pt] (a.south) to[bend right=20] node[below,font=\scriptsize,align=center]{signs $\Rightarrow$ hub directions (Sec.~\ref{sec:fwd})} (c.south);
\draw[->,cverm,line width=.9pt] (c.north) to[bend right=20] node[above,font=\scriptsize]{majority directions $\Rightarrow$ signs (Sec.~\ref{sec:back})} (a.north);
\end{tikzpicture}
\caption{Plan of the proof. Balanced signs exist exactly when a long arrangement exists.}
\label{fig:plan}
\end{figure}
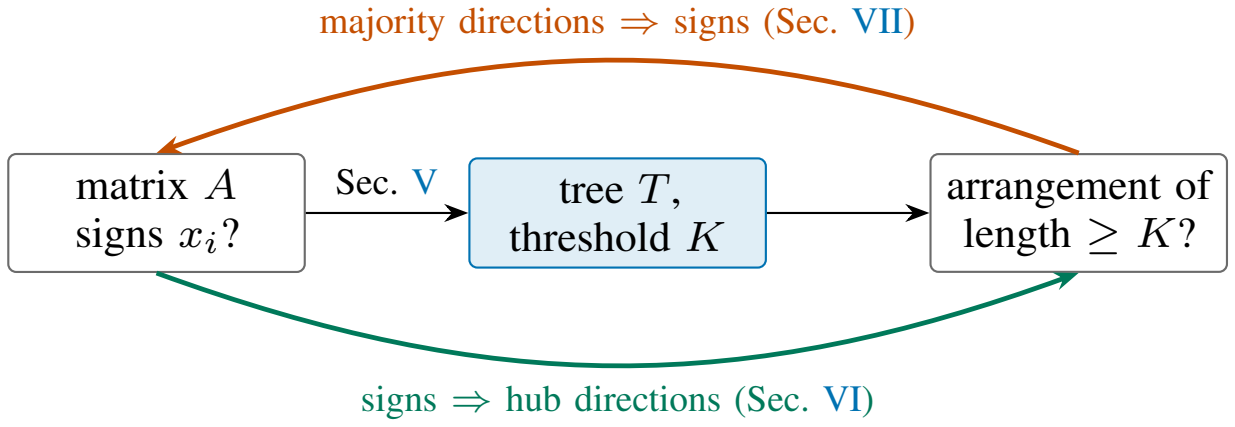

The natural idea is to make a vertex for each set and join it to its elements. This creates cycles. We instead give every element its own branch and write the set memberships into the \emph{degrees} of the vertices. Fig.~\ref{fig:plan} shows the plan.

\section{From Arrangements to Directions}\label{sec:score}
Orders are hard to handle directly. We replace them by directions on the edges. Direct every edge, and let $z_v$ be the number of incoming minus outgoing edges at $v$. For vectors $w$ and $a$ on the vertices define
\[
Q(w)=\sum_{u,v}|w_u-w_v|,\qquad P(a)=\sum_{u,v}\max(a_u,a_v),
\]
where both sums run over all ordered pairs, including $u=v$. The ideas in the next two lemmas appear together in an analysis of random trees \cite[Sec.~2]{random}. We state them in the form we need.

\begin{lemma}\label{sort}
$4M(G)=\max_zQ(z)$, where $z$ runs over all directions of the edges. For fixed directions, sorting the vertices by $z_v$ gives an arrangement of length at least $Q(z)/4$.
\end{lemma}
\begin{proof}
Let $S(p,z)=\sum_vp(v)z_v$. Each edge adds the position of its head minus that of its tail. So $S(p,z)\le D_G(p)$, with equality if every edge points to the later vertex. Now fix $z$ and write $z_i$ for the value at position $i$. Since the $z_i$ sum to zero,
\[
2S(p,z)=\sum_i(2i-N+1)z_i=\sum_{i<j}(z_j-z_i)\le \tfrac12Q(z),
\]
with equality when the values are sorted. Taking the maximum over $p$ and $z$ gives the claim.
\end{proof}

So for every integer $B$, using that $M(G)$ is an integer,
\begin{equation}\label{threshold}
M(G)\ge\lceil B/4\rceil\iff Q(z)\ge B\text{ for some directions.}
\end{equation}

The score $Q$ is large when the values $z_v$ are large in size and also balanced in sign. The next identity makes this exact. For $t\ge0$ let
\[
F_t(w)=\#\{v:w_v>t\}-\#\{v:w_v<-t\}.
\]

\begin{lemma}\label{squares}
For every integer vector $w$, with $|w|$ taken entry by entry,
\begin{equation}\label{energy}
Q(w)=P(|w|)-\sum_{t\ge0}F_t(w)^2.
\end{equation}
\end{lemma}
\begin{proof}
For integers $b,c$ let $\sigma=\sgn(b)\sgn(c)$. Then $|b-c|=\max(|b|,|c|)-\sigma\min(|b|,|c|)$. The last term counts the levels $t$ that both $|b|$ and $|c|$ exceed, with sign $\sigma$. Summing over all pairs gives a square for each level.
\end{proof}

\begin{figure}[t]
\centering
\begin{tikzpicture}[x=1cm,y=1cm]
\begin{scope}
\node[dot] (c) at (0,0) {};\foreach \a in {90,210,330} \draw[->,cblue,line width=1pt] (\a:.75)--(\a:.1);
\node[font=\scriptsize,align=center] at (0,-1.0) {all in: $|z|=3$};
\end{scope}
\begin{scope}[shift={(2.0,0)}]
\node[dot] (c) at (0,0) {};\foreach \a in {90,210} \draw[->,cblue,line width=1pt] (\a:.75)--(\a:.1);\draw[->,cverm,line width=1pt] (330:.1)--(330:.75);
\node[font=\scriptsize,align=center] at (0,-1.0) {mixed: $|z|=1$};
\end{scope}
\begin{scope}[shift={(3.7,-.55)}]
\draw[cgrey,->] (0,.55)--(3.7,.55) node[right,font=\scriptsize]{$z$};
\foreach \x in {.3,.7,2.9,3.3} \fill[cgreen] (\x,.55) circle (2.4pt);
\foreach \x/\l in {.5/{$-$},3.1/{$+$}} \node[font=\scriptsize] at (\x,.85) {\l};
\node[font=\scriptsize,align=center] at (1.85,.1) {balanced signs: every $F_t=0$};
\draw[dashed,cgrey] (1.8,.4)--(1.8,1.0);
\end{scope}
\end{tikzpicture}
\caption{What makes the score large. Edges at a vertex should all point the same way, and vertices with positive and negative values should balance at every level.}
\label{fig:score}
\end{figure}
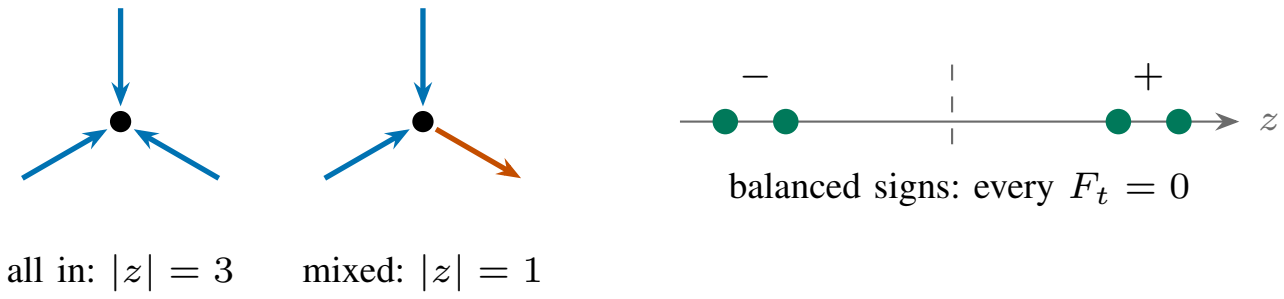

The first term rewards large $|z_v|$. The best case is that all edges at a vertex point the same way. The second term punishes imbalance at every level $t$ (Fig.~\ref{fig:score}). If one entry of $w$ changes by $s$, then $Q$ changes by at most $2(N-1)|s|$. We will use this to set the value at the root to zero.

\section{The Tree}\label{sec:tree}
\begin{figure*}[t]
\centering
\begin{tikzpicture}[x=1cm,y=1cm,hub/.style={circle,draw=cgrey,inner sep=0,minimum size=.55cm,font=\footnotesize},sp/.style={circle,draw=cgrey,inner sep=0,minimum size=.4cm,font=\scriptsize},lf/.style={circle,fill=black,inner sep=0,minimum size=2.6pt}]
\node[anchor=west,align=center,font=\footnotesize] at (-5.1,-.75) {$A=\begin{pmatrix}1&1\\0&1\end{pmatrix}$\\[4pt] $S_0=\{0,1\}$\\ $S_1=\{1\}$};
\node[hub,fill=clight] (r) at (5.2,.35) {$\rho$};
\foreach \k/\x/\l/\f/\a/\b in {0/0/{h_0}/cblue!25/2/1,1/3.5/{h_1}/cblue!25/2/3,2/7.0/{h_0'}/cverm!22/1/1,3/10.4/{h_1'}/cverm!22/1/1}{
 \node[hub,fill=\f] (h\k) at (\x,-.75) {$\l$};\draw (r)--(h\k);
 \foreach \q/\dx/\c in {0/-.75/\a,1/.75/\b}{
  \pgfmathtruncatemacro{\dg}{\c+1}
  \ifnum\c>1 \def\g{cgold!60}\else\def\g{white}\fi
  \node[sp,fill=\g] (s\k\q) at (\x+\dx,-1.85) {\dg};\draw (h\k)--(s\k\q);
  \foreach \t in {1,...,\c} {\node[lf] (l) at ({\x+\dx+(\t-(\c+1)/2)*.28},-2.65) {};\draw (s\k\q)--(l);}
  \node[font=\scriptsize] at (\x+\dx,-2.95) {row \q};}}
\node[anchor=west,font=\scriptsize] at (11.75,.35) {root};\node[anchor=west,font=\scriptsize] at (11.75,-.75) {hubs};
\node[anchor=west,font=\scriptsize,align=left] at (11.75,-1.85) {spokes\\ ($r$ copies)};\node[anchor=west,font=\scriptsize] at (11.75,-2.65) {leaves};
\end{tikzpicture}
\caption{The tree for a $2\times2$ matrix, with one of the $r$ copies of each spoke. The number in a spoke is its degree. Gold spokes record the ones of $A$: degree $j+3$ means that the element belongs to set $j$. Dummy hubs (red) have only spokes of degree 2.}
\label{fig:tree}
\end{figure*}
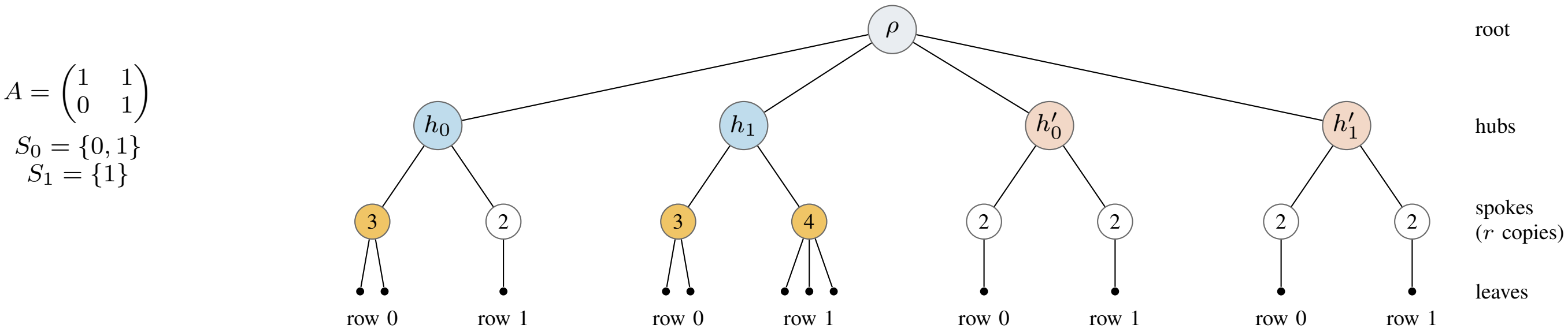

We now build a tree in which balancing the levels means balancing the rows of $A$. Number rows and columns from zero and set
\begin{equation}\label{scale}
\begin{gathered}H=2n,\qquad C=1+H+Hm(m+2),\\ r=256(H+1)C.\end{gathered}
\end{equation}
The tree $T$ has four layers (Fig.~\ref{fig:tree}).
\begin{itemize}
\item A \emph{root} $\rho$.
\item $H$ \emph{hubs} joined to the root. Each column $i$ has a real hub $h_i$ and a dummy hub $h_i'$.
\item For every hub, every row $j$ and every copy $1\le k\le r$, one \emph{spoke} joined to the hub.
\item New \emph{leaves} at each spoke. A spoke for row $j$ at the real hub $h_i$ gets $j+2$ leaves if $i\in S_j$. Every other spoke gets one leaf.
\end{itemize}
So a spoke has degree $j+3$ if it records ``element $i$ is in set $j$'', and degree 2 otherwise. All hubs have the same degree $mr+1$. For $m,n>0$ the diameter is exactly six.

Let $d_\rho=0$ and let $d_v$ be the degree of $v$ for all other vertices. The threshold is
\begin{equation}\label{cap}
B=P(d),\qquad K=\lceil B/4\rceil.
\end{equation}
This is the score we would get if every vertex except the root had all its edges in one direction and all levels were balanced. Only this number ignores the root degree. The arrangement itself includes the root and its edges.

Let $L$ be the number of leaves. For $m,n>0$ we have
\begin{equation}\label{sizes}
Hmr\le L,\quad N\le Cr,\quad N\le4L,\quad 256\,NH\le r^2 .
\end{equation}
The last inequality is the reason for making many copies. $N$ grows only linearly in $r$, so $r^2$ is much larger than $NH$. Table~\ref{tab:size} gives an impression of the numbers.

\begin{table}[t]
\caption{Size of the construction. It is polynomial, though not small.}
\label{tab:size}
\centering
\begin{tabular}{@{}rrrrrr@{}}
\toprule
$m$ & $n$ & $H$ & $C$ & Copies $r$ & Bound $Cr$ on $N$\\
\midrule
1 & 1 & 2 & 9 & 6\,912 & $6.2\cdot10^{4}$\\
2 & 2 & 4 & 37 & 47\,360 & $1.8\cdot10^{6}$\\
3 & 3 & 6 & 97 & 173\,824 & $1.7\cdot10^{7}$\\
5 & 10 & 20 & 721 & 3\,876\,096 & $2.8\cdot10^{9}$\\
\bottomrule
\end{tabular}
\end{table}

\section{Balanced Signs Give a Long Arrangement}\label{sec:fwd}
\begin{lemma}\label{forward}
If \eqref{rows} has a solution, then $M(T)\ge K$. This holds for any positive number of copies.
\end{lemma}
\begin{proof}
Give hub $h_i$ the sign $x_i$ and hub $h_i'$ the sign $-x_i$. At a positive hub direct all edges into the hub, and at a negative hub direct all edges out. At each spoke, continue so that all its edges point the same way relative to the spoke. Then $|z_v|=d_v$ for every vertex except possibly the root. The hub signs add up to zero, so $z_\rho=0$ as well.

It remains to check that all levels balance. Take one row $j$ and one copy. The spokes of degree $j+3$ sit below the hubs $h_i$ with $i\in S_j$, and their signs add up to $-b_j(x)=0$. All spokes of this row and copy together have sum zero, because the hub signs do. So the spokes of degree 2 balance too. Spokes in one group have the same number of leaves, so the leaves balance. Hubs balance because they have equal degree. Hence $F_t(z)=0$ for all $t$. Lemma~\ref{squares} gives $Q(z)=P(d)=B$, and \eqref{threshold} finishes the proof.
\end{proof}

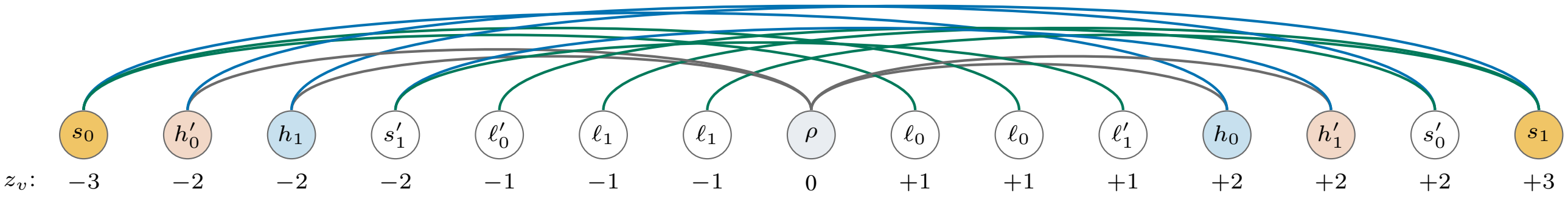
\begin{figure*}[t]
\centering
\begin{tikzpicture}[x=1.13cm,y=1cm]
\draw[cgrey,line width=.8pt] (7,.17) .. controls +(0,0.67) and +(0,0.67) .. (11,.17);
\draw[cblue,line width=.8pt] (0,.17) .. controls +(0,1.41) and +(0,1.41) .. (11,.17);
\draw[cgreen,line width=.8pt] (0,.17) .. controls +(0,1.09) and +(0,1.09) .. (8,.17);
\draw[cgreen,line width=.8pt] (0,.17) .. controls +(0,1.19) and +(0,1.19) .. (9,.17);
\draw[cgrey,line width=.8pt] (2,.17) .. controls +(0,0.78) and +(0,0.78) .. (7,.17);
\draw[cblue,line width=.8pt] (2,.17) .. controls +(0,1.51) and +(0,1.51) .. (14,.17);
\draw[cgreen,line width=.8pt] (5,.17) .. controls +(0,1.19) and +(0,1.19) .. (14,.17);
\draw[cgreen,line width=.8pt] (6,.17) .. controls +(0,1.09) and +(0,1.09) .. (14,.17);
\draw[cgrey,line width=.8pt] (1,.17) .. controls +(0,0.88) and +(0,0.88) .. (7,.17);
\draw[cblue,line width=.8pt] (1,.17) .. controls +(0,1.51) and +(0,1.51) .. (13,.17);
\draw[cgreen,line width=.8pt] (4,.17) .. controls +(0,1.19) and +(0,1.19) .. (13,.17);
\draw[cgrey,line width=.8pt] (7,.17) .. controls +(0,0.78) and +(0,0.78) .. (12,.17);
\draw[cblue,line width=.8pt] (3,.17) .. controls +(0,1.19) and +(0,1.19) .. (12,.17);
\draw[cgreen,line width=.8pt] (3,.17) .. controls +(0,0.98) and +(0,0.98) .. (10,.17);
\node[circle,draw=cgrey,fill=cgold!60,inner sep=0,minimum size=.52cm,font=\scriptsize] at (0,-.1) {$s_0$};\node[font=\scriptsize] at (0,-.62) {$-3$};
\node[circle,draw=cgrey,fill=cverm!22,inner sep=0,minimum size=.52cm,font=\scriptsize] at (1,-.1) {$h_0'$};\node[font=\scriptsize] at (1,-.62) {$-2$};
\node[circle,draw=cgrey,fill=cblue!22,inner sep=0,minimum size=.52cm,font=\scriptsize] at (2,-.1) {$h_1$};\node[font=\scriptsize] at (2,-.62) {$-2$};
\node[circle,draw=cgrey,fill=white,inner sep=0,minimum size=.52cm,font=\scriptsize] at (3,-.1) {$s_1'$};\node[font=\scriptsize] at (3,-.62) {$-2$};
\node[circle,draw=cgrey,fill=white,inner sep=0,minimum size=.52cm,font=\scriptsize] at (4,-.1) {$\ell_0'$};\node[font=\scriptsize] at (4,-.62) {$-1$};
\node[circle,draw=cgrey,fill=white,inner sep=0,minimum size=.52cm,font=\scriptsize] at (5,-.1) {$\ell_1$};\node[font=\scriptsize] at (5,-.62) {$-1$};
\node[circle,draw=cgrey,fill=white,inner sep=0,minimum size=.52cm,font=\scriptsize] at (6,-.1) {$\ell_1$};\node[font=\scriptsize] at (6,-.62) {$-1$};
\node[circle,draw=cgrey,fill=clight,inner sep=0,minimum size=.52cm,font=\scriptsize] at (7,-.1) {$\rho$};\node[font=\scriptsize] at (7,-.62) {0};
\node[circle,draw=cgrey,fill=white,inner sep=0,minimum size=.52cm,font=\scriptsize] at (8,-.1) {$\ell_0$};\node[font=\scriptsize] at (8,-.62) {$+1$};
\node[circle,draw=cgrey,fill=white,inner sep=0,minimum size=.52cm,font=\scriptsize] at (9,-.1) {$\ell_0$};\node[font=\scriptsize] at (9,-.62) {$+1$};
\node[circle,draw=cgrey,fill=white,inner sep=0,minimum size=.52cm,font=\scriptsize] at (10,-.1) {$\ell_1'$};\node[font=\scriptsize] at (10,-.62) {$+1$};
\node[circle,draw=cgrey,fill=cblue!22,inner sep=0,minimum size=.52cm,font=\scriptsize] at (11,-.1) {$h_0$};\node[font=\scriptsize] at (11,-.62) {$+2$};
\node[circle,draw=cgrey,fill=cverm!22,inner sep=0,minimum size=.52cm,font=\scriptsize] at (12,-.1) {$h_1'$};\node[font=\scriptsize] at (12,-.62) {$+2$};
\node[circle,draw=cgrey,fill=white,inner sep=0,minimum size=.52cm,font=\scriptsize] at (13,-.1) {$s_0'$};\node[font=\scriptsize] at (13,-.62) {$+2$};
\node[circle,draw=cgrey,fill=cgold!60,inner sep=0,minimum size=.52cm,font=\scriptsize] at (14,-.1) {$s_1$};\node[font=\scriptsize] at (14,-.62) {$+3$};
\node[font=\scriptsize,anchor=east] at (-.35,-.62) {$z_v$:};\end{tikzpicture}
\caption{A long arrangement built from balanced signs, for one set $S_0=\{0,1\}$, one copy and signs $x=(+,-)$. The vertices are sorted by $z_v$. The tree has 15 vertices, $B=456$ and $K=114$, and the arrangement has length 114. Hubs are blue (real) and red (dummy), and gold spokes have degree 3. Edge colors: gray at the root, blue between hub and spoke, green at the leaves.}
\label{fig:yes}
\end{figure*}

Fig.~\ref{fig:yes} shows the result for one set $\{0,1\}$ and signs $(+,-)$. Sorting by $z_v$ puts a vertex and its neighbors on opposite sides. The total length is exactly the threshold.

\textbf{Computing the threshold.} The value $B=P(d)$ can be found by counting. Let $c_s$ be the number of vertices with $d_v\le s$. Exactly $c_s^2-c_{s-1}^2$ ordered pairs have maximum $s$, so
\begin{equation}\label{hist}
B=\sum_{s\ge1}s\,(c_s^2-c_{s-1}^2).
\end{equation}
Table~\ref{tab:hist} does this for the tree in Fig.~\ref{fig:yes}.

\begin{table}[t]
\caption{Computing $B$ for the tree in Fig.~\ref{fig:yes}. The last column adds up to $B=456$.}
\label{tab:hist}
\centering
\begin{tabular}{@{}crrrr@{}}
\toprule
$s$ & Vertices with $d_v=s$ & $c_s$ & $c_s^2-c_{s-1}^2$ & times $s$\\
\midrule
0 & 1 & 1 & -- & 0\\
1 & 6 & 7 & 48 & 48\\
2 & 6 & 13 & 120 & 240\\
3 & 2 & 15 & 56 & 168\\
\bottomrule
\end{tabular}
\end{table}

The dummy hubs matter here. The signs $x_i$ themselves need not add up to zero, and the dummies absorb the difference.

\section{A Long Arrangement Gives Balanced Signs}\label{sec:back}
Let $m,n>0$ and $Q(z)\ge B$. Nothing is known about the directions, and many vertices may have mixed edges. The proof has three steps, listed in Table~\ref{tab:steps}.

\begin{table}[t]
\caption{Decoding in three steps. All error terms are small compared with $r$.}
\label{tab:steps}
\centering
\begin{tabular}{@{}cp{.50\linewidth}l@{}}
\toprule
Step & Claim & Bound\\
\midrule
1 & few edges disagree with the majority at their vertex & $\Delta\le16H$\\
2 & spoke counts follow the hub signs & $|R_t|<r/2$\\
3 & two consecutive counts isolate one row & $r\,|b_j(x)|<r$\\
\bottomrule
\end{tabular}
\end{table}

\textbf{Step 1: mixed directions are costly.} Set $w_\rho=0$ and $w_v=z_v$ for all other $v$. Let $\delta_v=d_v-|w_v|\ge0$ and $\Delta=\sum_v\delta_v$. For $v\ne\rho$, $\delta_v$ is twice the number of edges at $v$ that go against the majority.

\begin{lemma}\label{penalty}
If $Q(z)\ge B-e$ with $e\ge0$, then
\begin{equation}\label{budget}
\frac L2\Delta+\sum_{t\ge0}F_t(w)^2\le2NH+e.
\end{equation}
\end{lemma}
\begin{proof}
The root value has size at most $H$. Setting it to zero changes $Q$ by at most $2NH$, so $Q(w)\ge B-e-2NH$. With \eqref{energy} and $B=P(d)$ this becomes
\[
P(d)-P(|w|)+\sum_tF_t(w)^2\le2NH+e.
\]
In $P(d)-P(|w|)$ every pair contributes at least zero. Keep only pairs $(v,\ell)$ where $\ell$ is one of the $L$ leaves. Each contributes $\max(d_v,1)-\max(|w_v|,1)\ge\delta_v/2$. This is clear if $\delta_v=0$. Otherwise $d_v\ge2$. If $|w_v|\ge1$ the difference is $\delta_v$, and if $w_v=0$ it is $d_v-1\ge d_v/2$.
\end{proof}

For $e=0$, \eqref{sizes} gives
\begin{equation}\label{small}
\Delta\le\frac{4NH}L\le16H,\qquad |F_t(w)|\le\sqrt{2NH}<\frac r4 .
\end{equation}

\textbf{Step 2: reading the hub signs.} Let $\eta_h=1$ if $w_h\ge0$ and $\eta_h=-1$ otherwise. For a spoke $v$ let $h(v)$ be its hub. Define
\[
R_t=\sum_{v\text{ spoke},\ d_v>t}\eta_{h(v)}.
\]
If all edges followed the hub signs, the spokes would contribute exactly $-R_t$ to $F_t$.

\begin{lemma}\label{estimate}
For every $t\ge1$, $|R_t|\le|F_t(w)|+H+2\Delta$.
\end{lemma}
\begin{proof}
Let $u_v=1$ if the edge from the hub points into the spoke $v$, and $u_v=-1$ otherwise. At a hub $h$, at most $\delta_h/2$ spokes have $u_v=\eta_h$, since these edges go against the majority. So $\sum|u_v+\eta_{h(v)}|\le\sum_h\delta_h$. If $\delta_v=0$, the spoke contributes $u_v$ to $F_t$ exactly when $d_v>t$. If $\delta_v>0$, the contribution differs from this by at most $2\le2\delta_v$. Adding up, replacing the spoke contributions by $-\eta_{h(v)}$ costs at most $2\Delta$. For $t\ge1$, leaves and root contribute nothing, and hubs contribute at most $H$.
\end{proof}

\textbf{Step 3: one row at a time.}
\begin{lemma}\label{reverse}
If $M(T)\ge K$, then \eqref{rows} has a solution.
\end{lemma}
\begin{proof}
If $m=0$ or $n=0$, any signs work. Otherwise choose directions with $Q(z)\ge B$ by \eqref{threshold}. By \eqref{small} and Lemma~\ref{estimate},
\[
|R_t|<\frac r4+H+32H<\frac r2\qquad(t\ge1),
\]
since $132H<r$. Set $x_i=\eta_{h_i}$. The counts $R_{j+2}$ and $R_{j+3}$ differ only in the spokes of degree exactly $j+3$. There are $r$ of them for each $i\in S_j$, and none anywhere else. So
\begin{equation}\label{pulse}
R_{j+2}-R_{j+3}=r\,b_j(x).
\end{equation}
The left side is smaller than $r$ in size, and $b_j(x)$ is an integer. Hence $b_j(x)=0$ for every row.
\end{proof}

\begin{proof}[Proof of Theorem~\ref{main}]
Lemmas~\ref{forward} and~\ref{reverse} show that $A$ has balanced signs exactly when $M(T)\ge K$. The tree has at most $Cr$ vertices, which is polynomial in $m$ and $n$. Building it and computing $B$ takes polynomial time. So MaxLA is NP-hard on these trees, which have diameter six. The problem is in NP: an order is a certificate, its length can be computed quickly, and the tree and its diameter can be checked.
\end{proof}

\section{Two Examples}\label{sec:examples}
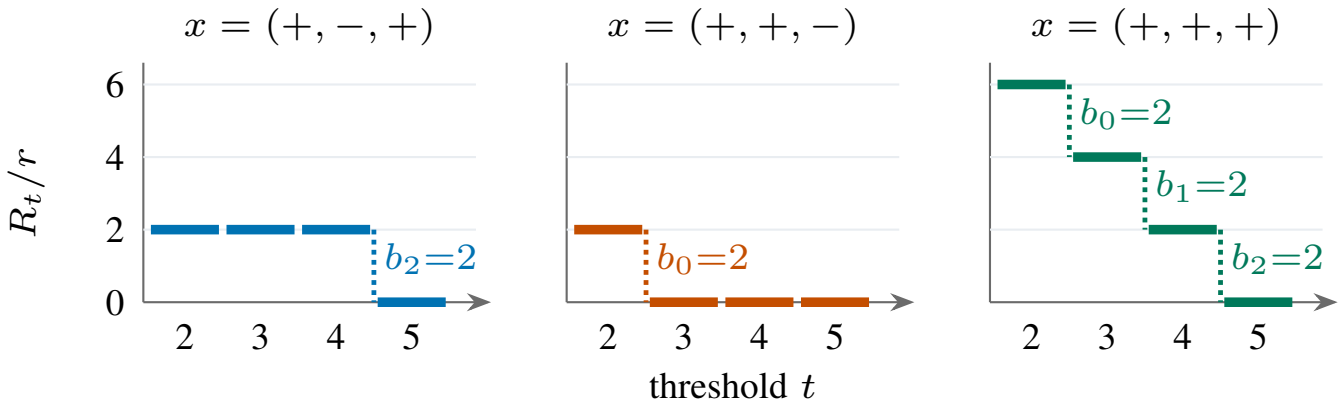
\begin{figure}[!htb]
\centering
\begin{tikzpicture}[x=.5cm,y=.24cm]
\draw[cgrey,->] (0.0,0)--(4.6,0);\draw[cgrey] (0.0,0)--(0.0,6.6);
\draw[clight] (0.0,2)--(4.4,2);\node[left,font=\scriptsize] at (0.0,2) {2};
\draw[clight] (0.0,4)--(4.4,4);\node[left,font=\scriptsize] at (0.0,4) {4};
\draw[clight] (0.0,6)--(4.4,6);\node[left,font=\scriptsize] at (0.0,6) {6};
\node[left,font=\scriptsize] at (0.0,0) {0};
\draw[cblue,line width=1.8pt] (0.1,2)--(1.0,2);\node[font=\scriptsize] at (0.55,-.95) {2};
\draw[cblue,line width=1.8pt] (1.1,2)--(2.0,2);\node[font=\scriptsize] at (1.55,-.95) {3};
\draw[cblue,line width=1.8pt] (2.1,2)--(3.0,2);\node[font=\scriptsize] at (2.55,-.95) {4};
\draw[cblue,densely dotted,line width=.9pt] (3.05,2)--(3.05,0);\node[cblue,font=\scriptsize,anchor=west,inner sep=1pt] at (3.1,1.2) {$b_2{=}2$};
\draw[cblue,line width=1.8pt] (3.1,0)--(4.0,0);\node[font=\scriptsize] at (3.55,-.95) {5};
\node[font=\scriptsize] at (2.2,7.6) {$x=(+,-,+)$};
\draw[cgrey,->] (5.6,0)--(10.2,0);\draw[cgrey] (5.6,0)--(5.6,6.6);
\draw[clight] (5.6,2)--(10.0,2);
\draw[clight] (5.6,4)--(10.0,4);
\draw[clight] (5.6,6)--(10.0,6);
\draw[cverm,line width=1.8pt] (5.699999999999999,2)--(6.6,2);\node[font=\scriptsize] at (6.1499999999999995,-.95) {2};
\draw[cverm,densely dotted,line width=.9pt] (6.6499999999999995,2)--(6.6499999999999995,0);\node[cverm,font=\scriptsize,anchor=west,inner sep=1pt] at (6.699999999999999,1.2) {$b_0{=}2$};
\draw[cverm,line width=1.8pt] (6.699999999999999,0)--(7.6,0);\node[font=\scriptsize] at (7.1499999999999995,-.95) {3};
\draw[cverm,line width=1.8pt] (7.699999999999999,0)--(8.6,0);\node[font=\scriptsize] at (8.15,-.95) {4};
\draw[cverm,line width=1.8pt] (8.7,0)--(9.6,0);\node[font=\scriptsize] at (9.15,-.95) {5};
\node[font=\scriptsize] at (7.8,7.6) {$x=(+,+,-)$};
\draw[cgrey,->] (11.2,0)--(15.799999999999999,0);\draw[cgrey] (11.2,0)--(11.2,6.6);
\draw[clight] (11.2,2)--(15.6,2);
\draw[clight] (11.2,4)--(15.6,4);
\draw[clight] (11.2,6)--(15.6,6);
\draw[cgreen,line width=1.8pt] (11.299999999999999,6)--(12.2,6);\node[font=\scriptsize] at (11.75,-.95) {2};
\draw[cgreen,densely dotted,line width=.9pt] (12.25,6)--(12.25,4);\node[cgreen,font=\scriptsize,anchor=west,inner sep=1pt] at (12.299999999999999,5.2) {$b_0{=}2$};
\draw[cgreen,line width=1.8pt] (12.299999999999999,4)--(13.2,4);\node[font=\scriptsize] at (12.75,-.95) {3};
\draw[cgreen,densely dotted,line width=.9pt] (13.25,4)--(13.25,2);\node[cgreen,font=\scriptsize,anchor=west,inner sep=1pt] at (13.299999999999999,3.2) {$b_1{=}2$};
\draw[cgreen,line width=1.8pt] (13.299999999999999,2)--(14.2,2);\node[font=\scriptsize] at (13.75,-.95) {4};
\draw[cgreen,densely dotted,line width=.9pt] (14.25,2)--(14.25,0);\node[cgreen,font=\scriptsize,anchor=west,inner sep=1pt] at (14.299999999999999,1.2) {$b_2{=}2$};
\draw[cgreen,line width=1.8pt] (14.299999999999999,0)--(15.2,0);\node[font=\scriptsize] at (14.75,-.95) {5};
\node[font=\scriptsize] at (13.399999999999999,7.6) {$x=(+,+,+)$};
\node[font=\scriptsize] at (7.8,-2.3) {threshold $t$};\node[rotate=90,font=\scriptsize] at (-1.55,3) {$R_t/r$};\end{tikzpicture}
\caption{Reading row sums from the counts $R_t$, for the three sets in the text. Each drop equals one row sum $b_j$, as in \eqref{pulse}. For balanced signs the curve would stay at zero, and no signs do this here.}
\label{fig:steps}
\end{figure}

\textbf{Three sets that cannot be balanced together.} Take $S_0=\{0,1\}$, $S_1=\{1,2\}$, $S_2=\{0,2\}$. Each set alone can be balanced. But $x_0=-x_1=x_2$ from the first two makes the third sum $\pm2$. Fig.~\ref{fig:steps} shows $R_t/r$ for three choices of signs. A drop between two levels reveals one row sum. For balanced signs the curve would be zero everywhere.

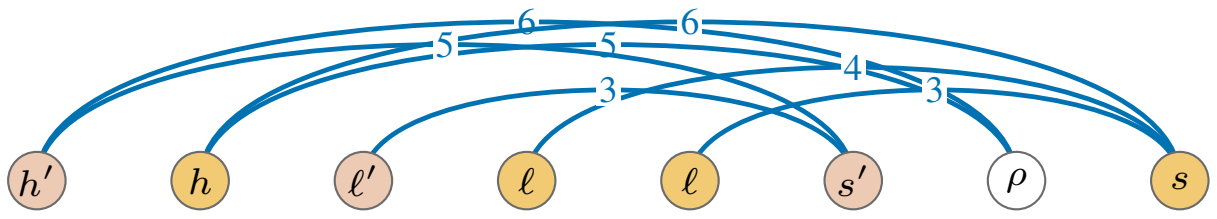
\begin{figure}[!htb]
\centering
\begin{tikzpicture}
\draw[cblue,line width=.9pt] (1.080,0) .. controls +(0,1.200) and +(0,1.200) .. (6.480,0);
\node[font=\scriptsize,text=cblue,fill=white,inner sep=.6pt] at (3.780,0.900) {5};
\draw[cblue,line width=.9pt] (0.000,0) .. controls +(0,1.400) and +(0,1.400) .. (6.480,0);
\node[font=\scriptsize,text=cblue,fill=white,inner sep=.6pt] at (3.240,1.050) {6};
\draw[cblue,line width=.9pt] (1.080,0) .. controls +(0,1.400) and +(0,1.400) .. (7.560,0);
\node[font=\scriptsize,text=cblue,fill=white,inner sep=.6pt] at (4.320,1.050) {6};
\draw[cblue,line width=.9pt] (0.000,0) .. controls +(0,1.200) and +(0,1.200) .. (5.400,0);
\node[font=\scriptsize,text=cblue,fill=white,inner sep=.6pt] at (2.700,0.900) {5};
\draw[cblue,line width=.9pt] (4.320,0) .. controls +(0,0.800) and +(0,0.800) .. (7.560,0);
\node[font=\scriptsize,text=cblue,fill=white,inner sep=.6pt] at (5.940,0.600) {3};
\draw[cblue,line width=.9pt] (3.240,0) .. controls +(0,1.000) and +(0,1.000) .. (7.560,0);
\node[font=\scriptsize,text=cblue,fill=white,inner sep=.6pt] at (5.400,0.750) {4};
\draw[cblue,line width=.9pt] (2.160,0) .. controls +(0,0.800) and +(0,0.800) .. (5.400,0);
\node[font=\scriptsize,text=cblue,fill=white,inner sep=.6pt] at (3.780,0.600) {3};
\node[circle,draw=cgrey,fill=white,inner sep=0,minimum size=.38cm,font=\scriptsize] at (6.480,0) {$\rho$};
\node[circle,draw=cgrey,fill=cgold!55,inner sep=0,minimum size=.38cm,font=\scriptsize] at (1.080,0) {$h$};
\node[circle,draw=cgrey,fill=cverm!30,inner sep=0,minimum size=.38cm,font=\scriptsize] at (0.000,0) {$h'$};
\node[circle,draw=cgrey,fill=cgold!55,inner sep=0,minimum size=.38cm,font=\scriptsize] at (7.560,0) {$s$};
\node[circle,draw=cgrey,fill=cverm!30,inner sep=0,minimum size=.38cm,font=\scriptsize] at (5.400,0) {$s'$};
\node[circle,draw=cgrey,fill=cgold!55,inner sep=0,minimum size=.38cm,font=\scriptsize] at (4.320,0) {$\ell$};
\node[circle,draw=cgrey,fill=cgold!55,inner sep=0,minimum size=.38cm,font=\scriptsize] at (3.240,0) {$\ell$};
\node[circle,draw=cgrey,fill=cverm!30,inner sep=0,minimum size=.38cm,font=\scriptsize] at (2.160,0) {$\ell'$};
\end{tikzpicture}
\caption{The tree for $A=(1)$ with a single copy, arranged with total length 32. This reaches the threshold although no balanced signs exist. Primes mark the dummy branch.}
\label{fig:single}
\end{figure}

\textbf{Why one copy is not enough.} For $A=(1)$ no signs work. With only one copy ($r=1$) the tree has eight vertices, and \eqref{cap} gives $B=126$ and $K=32$. Fig.~\ref{fig:single} shows an arrangement of length exactly 32. So the test would wrongly say yes. The copies are needed to make the error terms small. We do not claim that $r$ must be as large as in \eqref{scale}.

\section{Consequences}\label{sec:cons}
\begin{proposition}\label{gap}
If $m,n>0$ and $A$ has no balanced signs, then $M(T)<B/4-NH/2$. So for every fixed $c>0$, it is NP-hard to compute $M(T)$ on trees of diameter six with error at most $cN$.
\end{proposition}
\begin{proof}
Suppose $4M(T)\ge B-2NH$. Lemma~\ref{penalty} with $e=2NH$ gives $\Delta\le32H$ and $|F_t(w)|\le\sqrt{4NH}\le r/8$. Then $|R_t|\le r/8+65H<r/2$, and \eqref{pulse} again gives balanced signs. This proves the first claim. For the second, add zero columns until $H>4c$. The two cases now differ by more than $NH/2>2cN$, so an estimate with error $cN$ tells them apart.
\end{proof}

This does not rule out good relative approximation. The average length over all orders is $(N-1)(N+1)/3$, so $M(T)$ is always of order $N^2$.

\begin{proposition}\label{ptas}
For every fixed $0<\varepsilon<1$ there is a polynomial-time algorithm that finds an arrangement of any tree with length at least $(1-\varepsilon)M(T)$.
\end{proposition}
\begin{proof}
Let $k=\lceil6/\varepsilon\rceil$. Cut the $N$ positions into $k$ blocks of almost equal size (Fig.~\ref{fig:blocks}). Round every position down to the start of its block. This changes each edge length by at most $N/k$.

The best rounded arrangement can be computed exactly. Root the tree. For each subtree, store the best rounded length for every choice of the root's block and every vector that says how many vertices are in each block. Merge the children one by one: add the vectors and the lengths, and add the rounded length of the joining edge. There are at most $k(N+1)^k$ states, which is polynomial for fixed $k$. At the end, place the vertices of each block in any order.

Fig.~\ref{fig:algo} lists the steps. Rounding is used twice, so the loss is at most $2(N-1)N/k\le\varepsilon(N-1)(N+1)/3\le\varepsilon M(T)$.
\end{proof}

\begin{figure}[!htb]
\centering
\begin{tikzpicture}[x=.37cm,y=1cm]
\foreach \b/\f in {0/cblue!12,1/cgold!25,2/cblue!12,3/cgold!25} \fill[\f] (\b*5-.4,-.28) rectangle (\b*5+4.4,.28);
\foreach \i in {0,...,19} \draw[cgrey,fill=white] (\i,0) circle (.09cm);
\foreach \b in {0,...,3} {\fill[cverm] (\b*5,0) circle (.09cm);\node[font=\scriptsize] at (\b*5+2,-.5) {block \b};}
\draw[cblue,line width=.9pt] (3,.12) .. controls (3,1.0) and (17,1.0) .. (17,.12);
\draw[cverm,dashed,line width=.9pt] (0,.12) .. controls (0,1.35) and (15,1.35) .. (15,.12);
\node[cblue,font=\scriptsize] at (10.4,.6) {true length 14};\node[cverm,font=\scriptsize] at (4.6,1.12) {rounded: 15};
\end{tikzpicture}
\caption{Rounding for the approximation scheme, with $N=20$ and $k=4$. Each position moves to the start of its block, so an edge length changes by at most $N/k=5$.}
\label{fig:blocks}
\end{figure}
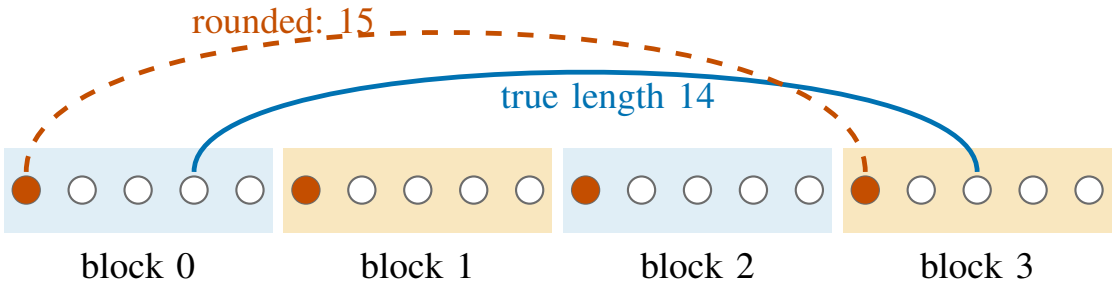

\begin{figure}[!htb]
\small\hrule\vspace{4pt}
\textbf{Input:} tree $T$ with $N$ vertices, $0<\varepsilon<1$.\\
1.\ $k\leftarrow\lceil6/\varepsilon\rceil$. Cut positions $0,\dots,N-1$ into $k$ blocks.\\
2.\ Let $f(b)$ be the first position of block $b$. Root $T$.\\
3.\ For each vertex $v$, from the leaves up:\\
\hspace*{1.2em}start a table for $v$ alone, one entry per block;\\
\hspace*{1.2em}for each child $u$, combine the tables of $v$ and $u$:\\
\hspace*{2.4em}value $=$ value$_v$ $+$ value$_u$ $+\,|f(b_v)-f(b_u)|$,\\
\hspace*{2.4em}counts $=$ counts$_v$ $+$ counts$_u$,\\
\hspace*{2.4em}drop entries that overfill a block,\\
\hspace*{2.4em}keep the best value for each block and count vector.\\
4.\ At the root take the best entry that fills all blocks.\\
5.\ Trace it back and order each block freely.
\vspace{3pt}\hrule
\caption{The approximation scheme for trees.}
\label{fig:algo}
\end{figure}

\begin{corollary}
Minimum linear arrangement is NP-complete on complements of trees of diameter six. MaxLA is NP-complete on trees of pathwidth at most three.
\end{corollary}
\begin{proof}
For any order, the lengths in a graph and in its complement add up to $\binom{N+1}3$. So a maximum for $T$ is a minimum for its complement. For the second claim, list the vertices of $T$ in depth-first order and use the path from the root to each vertex as a bag. This is a path decomposition with bags of size at most four, and it can be part of the certificate.
\end{proof}

\section{What Has Been Verified}
Table~\ref{tab:verif} gives the scope. The Lean files (Lean 4.37.1 with Mathlib) define trees, layouts and the matrix problem directly. The theorem \texttt{MaxTree.correct} proves the equivalence of Lemmas~\ref{forward} and~\ref{reverse} for every matrix at the chosen number of copies. The theorem \texttt{MaxTree.reduction} adds that the output is a tree of polynomial size in which any two vertices are joined by a walk of length at most six. The sorting part adapts an earlier formal development \cite{thistle}. NP-hardness of the balancing problem is taken from \cite{cnn}. Fig.~\ref{fig:lean} shows the main statement.

\begin{figure}[!htb]
\small\hrule\vspace{3pt}
\begin{verbatim}
def ZeroDiscrepancy : Prop :=
  exists x : Fin n -> Int,
    (forall i, UnitSign (x i)) and
    forall j, row A x j = 0

def MaxLAYes (G : SimpleGraph V) (K : Int)
  : Prop := exists p :
    Layout V (Fintype.card V), K <= cost G p

theorem correct : ZeroDiscrepancy A <->
  MaxLAYes (outputTree A) (threshold A)
\end{verbatim}
\vspace{-2pt}\hrule
\caption{The formal statement, with logical symbols written in ASCII.}
\label{fig:lean}
\end{figure}

\begin{table}[!htb]
\caption{Scope of verification.}
\label{tab:verif}
\centering
\begin{tabular}{@{}lccc@{}}
\toprule
Statement & By hand & Lean & Script\\
\midrule
Signs $\Leftrightarrow$ long arrangement & \checkmark & \checkmark & --\\
Tree, size and threshold bounds & \checkmark & \checkmark & --\\
Certificate test & \checkmark & \checkmark & --\\
Hardness of balancing & \multicolumn{3}{c}{cited from \cite{cnn}}\\
Running times, NP-completeness & \checkmark & -- & --\\
Examples of Section~\ref{sec:examples} & \checkmark & -- & \checkmark\\
Consequences & \checkmark & -- & --\\
\bottomrule
\end{tabular}
\end{table}

\section{Conclusion}
Finding the longest arrangement of a tree is NP-complete, although the shortest one is easy to find. Diameter six is already enough. The hardness comes from balance: a long arrangement needs balanced signs at every degree level, and degrees can encode any set system.

Two questions remain. Our tree uses its third layer to vary the degrees of the spokes. Is the problem still hard on trees of diameter at most five? And can the approximation scheme run in time $f(1/\varepsilon)N^{O(1)}$, with an exponent that does not depend on $\varepsilon$?

\section*{Use of AI}
GPT-6.3 Astra found the proofs, wrote the Lean code and drafted the original manuscript. Claude Opus 5.6 and Gemini 4 Neon reviewed the underlying result. Claude Opus 5.6 also reviewed the manuscript and prepared this condensed version with its figures. The Lean files and scripts are provided as ancillary files.


\begin{thebibliography}{99}
\bibitem{chung} F. R. K. Chung, ``On optimal linear arrangements of trees,'' \emph{Comput. Math. Appl.}, vol.~10, no.~1, pp.~43--60, 1984, doi: \href{https://doi.org/10.1016/0898-1221(84)90085-3}{10.1016/0898-1221(84)90085-3}.
\bibitem{main} L. Alemany-Puig, J. L. Esteban, and R. Ferrer-i-Cancho, ``Maximum linear arrangement: exact algorithms for specific classes of graphs and approximation algorithms for wide classes of graphs,'' \emph{J. Comb. Optim.}, vol.~52, no.~2, art.~16, 2026, doi: \href{https://doi.org/10.1007/s10878-026-01454-z}{10.1007/s10878-026-01454-z}.
\bibitem{thesis} L. Alemany-Puig, ``Theory, algorithms and applications of linear arrangements of trees: generation, expectation and optimization,'' Ph.D. dissertation, Univ. Polit\`ecnica de Catalunya, 2024, doi: \href{https://doi.org/10.5821/dissertation-2117-424527}{10.5821/dissertation-2117-424527}.
\bibitem{das} A. Das and J. Needleman, ``Maximum linear arrangement is NP complete on bipartite graphs,'' \arx{2610.12613v2}, 2026.
\bibitem{devos} M. DeVos and K. Nurse, ``Maximum directed linear arrangement,'' \arx{1810.12277v3}, 2025.
\bibitem{branch} M. Ga{\l}\k{a}zka and H. Wdowicka, ``Maximum linear arrangement of trees with few branching vertices,'' software, accessed Dec.~30, 2026. [Online]. Available: \href{https://github.com/mgalazka84/maxla-branching-trees}{github.com/mgalazka84/maxla-branching-trees}.
\bibitem{planar} L. Alemany-Puig, J. L. Esteban, and R. Ferrer-i-Cancho, ``The maximum linear arrangement problem for trees under projectivity and planarity,'' \emph{Inf. Process. Lett.}, vol.~183, art.~106400, 2024, doi: \href{https://doi.org/10.1016/j.ipl.2023.106400}{10.1016/j.ipl.2023.106400}.
\bibitem{nurse} K. L. Nurse, ``Maximum linear arrangement of directed graphs,'' M.S. thesis, Simon Fraser Univ., 2019. [Online]. Available: \href{https://summit.sfu.ca/item/19406}{summit.sfu.ca/item/19406}.
\bibitem{cnn} M. Charikar, A. Newman, and A. Nikolov, ``Tight hardness results for minimizing discrepancy,'' in \emph{Proc. 22nd ACM-SIAM Symp. Discrete Algorithms (SODA)}, 2011, pp.~1607--1614, doi: \href{https://doi.org/10.1137/1.9781611973082.124}{10.1137/1.9781611973082.124}.
\bibitem{random} ZachL111, ``How often is a bipartite maximum linear arrangement optimal?'' AI-generated online manuscript, not peer reviewed, accessed Dec.~30, 2026. [Online]. Available: \href{https://github.com/ZachL111/open-conjectures-public/blob/main/problems/tree-arrangements/proof.md}{github.com/ZachL111}.
\bibitem{thistle} S M Abdulla Al Mamun, ``A linear number of thistles in maximum linear arrangements of trees,'' unpublished manuscript.
\end{thebibliography}
\end{document}